\documentclass[a4paper,11pt]{article}
\pdfoutput=1
\usepackage{jheppub}
\usepackage[T1]{fontenc}
\usepackage{lmodern}
\usepackage{booktabs}
\usepackage{multirow}
\usepackage{array}
\usepackage{xcolor}
\usepackage{float}
\usepackage{placeins}
\usepackage{enumitem}
\usepackage{bm}
\usepackage{adjustbox}
\usepackage{amsmath}
\usepackage{tikz}
\usetikzlibrary{arrows.meta} %
\usepackage{subcaption}
\usepackage[normalem]{ulem}

\usepackage{xspace}

\let\originalleft\left
\let\originalright\right
\renewcommand{\left}{\mathopen{}\mathclose\bgroup\originalleft}
\renewcommand{\right}{\aftergroup\egroup\originalright}

\newcommand{\pythia}{P\protect\scalebox{0.8}{YTHIA}\xspace}
\newcommand{\herwig}{H\protect\scalebox{0.8}{ERWIG}\xspace}

\newcommand{\fastjet}{F\protect\scalebox{0.8}{AST}J\protect\scalebox{0.8}{ET}\xspace}

\newcommand{\softdrop}{\textsf{SoftDrop }}

\def\beq{\begin{equation}}  
\def\eeq{\end{equation}}
\def\({\left(}
\def\){\right)}
\def\[{\left[}
\def\]{\right]}

\newcommand{\pT}{p_{T}}
\newcommand{\GeV}{\,\mathrm{GeV}}
\newcommand{\TeV}{\,\mathrm{TeV}}
\newcommand{\sqrts}{\sqrt{s}}
\newcommand{\dR}{\Delta R}
\newcommand{\js}{j^{*}}
\newcommand{\jf}{j_{f}}
\newcommand{\akt}{anti-$k_T$}
\newcommand{\Nhard}{N_{\mathrm{hard}}}
\newcommand{\flead}{f_{\mathrm{lead}}}
\newcommand{\fblob}{f_{\mathrm{blob}}}
\newcommand{\Rsix}{R_{68}}
\newcommand{\Rd}{R_{d}}

\renewcommand{\arraystretch}{1.12}
\newcommand{\AucRHICcbwavtagB}{0.843}

\newcommand{\AucRHIClhwavtagB}{0.903}

\newcommand{\MwinQCDWmsdI}{11}

\newcommand{\MwinQCDWmwavI}{21}

\newcommand{\MwinWmsdI}{63}

\newcommand{\MwinWmwavI}{68}

\newcommand{\MwintopmsdI}{30}

\newcommand{\MwintopmwavI}{33}

\newcommand{\RoneStarFive}{0.34}
\newcommand{\RoneStarSix}{0.68}

\newcommand{\SysAucRHICAkt}{0.700}

\newcommand{\SysAucRHICNom}{0.738}

\newcommand{\AucRHIClhtagB}{0.845}

\newcommand{\SvAucLHCaRdB}{0.705}

\newcommand{\SvAucRHICRdB}{0.714}

\newcommand{\WtIdHierB}{33}

\newcommand{\WtIdMassB}{66}

\newcommand{\Rseed}{R_{\mathrm{anti}\text{-}k_T}}

\renewcommand{\arraystretch}{1.12}
\title{Multiscale jet morphology as a tool to reveal  jet substructure}

\author[a]{Ethan Fajardo}
\author[a]{Roli Esha}
\author[b, c]{Oleh Fedkevych}
\author[a]{Axel Drees}

\affiliation[a]{Department of Physics and Astronomy, Stony Brook University, Stony Brook, NY 11794, USA}
\affiliation[b]{University of Jyv\"askyl\"a, Department of Physics, P.O. Box 35, FI-40014 University of Jyv\"askyl\"a, Finland}
\affiliation[c]{Helsinki Institute of Physics, P.O. Box 64, FI-00014 University of Helsinki, Finland}

\emailAdd{ethan.fajardo@stonybrook.edu}
\emailAdd{roli.esha@stonybrook.edu}
\emailAdd{oleh.o.fedkevych@jyu.fi}
\emailAdd{axel.drees@stonybrook.edu}
\abstract{
We present a generic framework for studying the substructure of hadronic jets based on the \textit{Starlet} wavelet transform and computer vision techniques.
Our algorithm determines the jet radius dynamically, which makes it a jet substructure observable that separates quark- from gluon-initiated jets, and it provides a multiscale event representation that resolves small- and large-scale structures within QCD jets.
We argue that such a multiscale representation of QCD jets enables various types of jet substructure studies.
We illustrate this point by constructing efficient jet taggers based on a new set of jet substructure observables, which we refer to as ``jet morphology,'' constructed with the help of wavelet analysis.
We demonstrate the efficiency of this approach by considering quark-versus-gluon, light-versus-heavy and charm-versus-bottom jet discrimination alongside the identification of two- and three-prong structures arising from the hadronic decays of heavy boosted particles.
}

\keywords{Jets, Jet substructure, Jet reconstruction, Wavelets, Heavy-flavor jets, Boosted objects, Jet tagging, Prong-finding}

\begin{document}
\maketitle
\flushbottom

\section{Introduction}
\label{sec:intro}
Nearly five decades  after the seminal work on QCD jets by George Sterman and Steven Weinberg~\cite{Sterman:1977wj}, the field of jet physics has matured into a rich and diverse area of research, with many important directions having emerged.
In particular, jet measurements were used to extract the strong coupling constant~\cite{Britzger:2017maj, CMS:2013vbb, ATLAS:2017qir, ATLAS:2015yaa, CMS:2014mna}, to constrain parton distribution functions (PDFs)~\cite{ATLAS:2021qnl, ATLAS:2013pbc, CMS:2014qtp, CMS:2016lna, AbdulKhalek:2020jut, Harland-Lang:2017ytb, Pumplin:2009nk, Watt:2013oha}, to test high-precision perturbative QCD calculations~\cite{CMS:2021iwu, ALICE:2021njq, Caletti:2021oor, Reichelt:2021svh}, to study heavy-quark emission patterns~\cite{Dhani:2025fbk, Yang:2024awm, Dhani:2024gtx, Fedkevych:2022mid, Ghira:2026vzw}, and to search for heavy, hadronically decaying resonances
predicted by various beyond-the-Standard-Model theories~\cite{Soper:2010xk, Godbole:2014cfa, Chen:2014dma, Adams:2015hiv}.
Jet substructure observables are also actively used as input variables for machine learning algorithms, see \textit{e.g.} Refs.~\cite{Larkoski:2017jix,Kasieczka:2019dbj,Benato:2020sbi}, and for particle tagging purposes~\cite{Fedkevych:2022mid, Caletti:2021ysv, Dreyer:2021hhr, Cavallini:2021vot, Khosa:2021cyk, Dreyer:2020brq, Baron:2023hkp}.
They are also sensitive to interactions between the partons produced in a hard-scattering process and the dense medium formed in proton-nucleus ($p+A$) or nucleus-nucleus ($A+A$) collisions (see \textit{e.g.} Refs.~\cite{Lapidus:2017dek, Zapp:2017ria, Tywoniuk:2017dzi, Casalderrey-Solana:2017mjg, Casalderrey-Solana:2019ubu, Mangano:2017plv,Qin:2017roz,Milhano:2017nzm,Chang:2017gkt, KunnawalkamElayavalli:2017hxo, Chien:2024uax}) and, provide an important tool for studying the signatures of quark-gluon plasma (QGP). 
The reader can find more information in dedicated reviews and textbooks, \textit{e.g.}~\cite{Salam:2010nqg, Larkoski:2017jix, Marzani:2019hun}.

Apart from the theoretical studies, jet substructure has been measured extensively in proton-proton ($p+p$) collisions at the LHC.
These measurements include jet shapes and charged-particle fragmentation, the jet mass, the jet charge and color flow, groomed observables such as the momentum-sharing fraction and the groomed jet radius, jet angularities and $N$-subjettiness ratios, the primary Lund jet plane, track functions and energy correlators, as well as the substructure of heavy-flavor jets, which led to the direct observation of the dead-cone effect~\cite{ALICE:2021aqk},
see Refs.~\cite{Kogler:2018hem, Cunqueiro:2021wls} for reviews.
Jet substructure has also been measured in proton-lead collisions by ALICE~\cite{ALICE:2017nij,ALICE:2026zyx,ALICE:2026giw}, providing constraints on cold-nuclear-matter effects, and in lead-lead collisions by CMS~\cite{CMS:2013lhm,CMS:2016qnj,CMS:2017qlm,CMS:2018zze,CMS:2018fof,CMS:2018jco,CMS:2020plq,CMS:2021nhn,CMS:2024zjn,CMS:2025ydi,CMS:2026bmz,CMS:2026szl}, \mbox{ATLAS}~\cite{ATLAS:2019pid,ATLAS:2022vii,ATLAS:2023hso,ATLAS:2025svn}, and ALICE~\cite{ALICE:2017nij,ALICE:2018dxf,ALICE:2019whv,ALICE:2019ykw,ALICE:2021vrw,ALargeIonColliderExperiment:2021mqf,ALICE:2022vsz,ALICE:2023dwg,ALICE:2024fip,ALICE:2024jtb,ALICE:2026smt,ALICE:2026mrh}, probing cold- and hot-nuclear-matter effects on the internal structure and radiation pattern of jets.

Whereas jet substructure has been studied extensively at the LHC, jets at RHIC have received much less attention.
The STAR Collaboration measured $D^{*}$ mesons in jets~\cite{STAR:2009kkp}, groomed jet substructure observables~\cite{STAR:2020ejj}, the jet mass~\cite{STAR:2021lvw}, the CollinearDrop jet mass~\cite{Song:2023sxb} and energy correlators within jets~\cite{STAR:2025jut,STARCollaboration:2026kaa} in $p+p$ collisions at $\sqrt{s}=200\GeV$, as well as the dependence of jet energy loss on the jet substructure~\cite{STAR:2021kjt} and baryon-to-meson ratios in jets~\cite{STAR:2026liw} in Au+Au collisions at $\sqrt{s_{NN}}=200\GeV$.
The PHENIX Collaboration extracted jet fragmentation properties from two-particle correlations in $p+p$~\cite{PHENIX:2006gto}, $d+$Au~\cite{PHENIX:2005veb,PHENIX:2020alr} and Au+Au~\cite{PHENIX:2012aba,PHENIX:2020alr} collisions, and recently measured the substructure of reconstructed jets in $p+p$ collisions~\cite{PHENIX:2025pqz}.

Most modern jet substructure studies at RHIC and the LHC are based upon iterative clustering algorithms such as \akt{}~\cite{Cacciari:2008gp}. 
The simplicity of the \akt{} algorithm, its infrared and collinear (IRC) safety, and its fast implementation as provided by the \fastjet code~\cite{Cacciari:2011ma} make it a tool whose importance for both the theoretical and experimental communities cannot be overestimated.
Iterative declustering techniques such as the modified Mass Drop Tagger (mMDT)~\cite{Dasgupta:2013ihk}, \softdrop~\cite{Larkoski:2014wba}
and  Recursive \softdrop~\cite{Dreyer:2018tjj} are actively used for tagging jets emerging from hadronic decays of boosted bosons and top quarks, see also  Refs.~\cite{Kaplan:2008ie, Plehn:2010st}.

Despite their usefulness, the aforementioned algorithms have certain disadvantages.
For example, the radius parameter $R$ used in  the $k_T$ family of jet clustering algorithms is, to some extent, arbitrary\footnote{In this paper, for the sake of simplicity, we call the radius parameter $R$ the jet radius.}.
Different choices of $R$ can significantly change the jet substructure. 
For example, by increasing the jet radius one increases the number of particles from the underlying event (UE) and pileup clustered into the jet.
Since the size of UE and pileup contributions depends on the center-of-mass collision energy, the substructure of jets with the same $R$ measured, say, at RHIC and the LHC cannot be unambiguously compared to each other due to the different amount of contamination from UE and pileup captured by jets at these two colliders. 
Quark- and gluon-initiated jets also tend to show different distributions of particles with respect to the jet axis, an effect that is usually studied with specific jet substructure observables, \textit{e.g.} jet angularities~\cite{Berger:2003iw, Almeida:2008yp, Larkoski:2014pca}.
Jets originating from hadronic decays of boosted heavy particles may also have radii significantly larger than ``standard'' QCD background jets. 
Therefore, it is desirable to have jet reconstruction algorithms with a dynamic jet radius that reflects the physics under consideration. 

Several solutions to the problem of arbitrariness in the
choice of jet radius have been discussed in the literature. 
In particular, the notion of an ``optimal jet radius'' was introduced in Refs.~\cite{Cacciari:2008gd, Soyez:2010rg}, where jet radii were adjusted to improve the kinematic reconstruction of jets, for example of dijet resonances, and characteristic angular scales of a jet
were extracted from angular structure functions in Ref.~\cite{Jankowiak:2011qa}. 
New jet clustering algorithms with a variable effective distance parameter $R_{\rm eff}(\pT)$ were proposed in Refs.~\cite{Krohn:2009zg, Lapsien:2016zor}.
A similar approach was also used in Ref.~\cite{Mukhopadhyaya:2023rsb}, where the fixed radius parameter $R$ was replaced by $R_0 + \sigma_i$ with a constant parameter $R_0$  and $\sigma_i$ dynamically changing after each algorithm iteration. 
A statistical approach based on the Expectation-Maximization
algorithm, allowing for automatic determination of the jet radius, was proposed in Ref.~\cite{Mackey:2015hwa}.
A new  jet clustering algorithm named SIFT (Scale-Invariant Filtered Tree) for reconstruction of variable-large-radius jets was recently proposed in  Ref.~\cite{Larkoski:2023nye}. 
It was demonstrated that the SIFT approach allows for very efficient identification of prong-like structures inside jets, which is needed to identify jets emerging from the decays of heavy boosted particles, see also related works~\cite{Ellis:2012sn, Chien:2013kca, Nachman:2014kla, Mondal:2023law}.

However, most of the aforementioned works target specific tasks such as optimization of reconstruction performance or prong identification.
In this study our aim is not to develop yet another jet clustering algorithm with a dynamic radius parameter or to introduce another efficient tagger of jets originating from hadronic decays of boosted bosons but rather to set up a general framework which explores the multi-resolution nature of jets and allows for various types of jet substructure studies. 
From this point of view, we consider the results on dynamic jet radius determination and jet tagging presented in this paper as important and useful byproducts. 
Our approach is based upon a combination of multi-resolution wavelet analysis and computer vision algorithms. 
Originally developed by Jean Morlet as a way to circumvent the limitations of the short-time Fourier transform, and later placed on a firm mathematical foundation by Ingrid Daubechies~\cite{daubechies1992ten}, wavelet analysis has since found many industrial applications, including, but not limited to, signal decomposition, image compression, computer vision, data processing, and market analysis~\cite{addison2017illustrated}.
The multi-resolution power of wavelet decomposition, that is, its ability to separate  small- and large-scale features of a signal, has also proven valuable in physics.
In particular, wavelets were applied to turbulence studies~\cite{Altaisky:2017zvk}, gamma-ray astronomy~\cite{McDermott:2015ydv}, boosted boson tagging~\cite{Rentala:2014bxa, Monk:2014uza}, event denoising and jet substructure studies~\cite{Monk:2014uza}, pileup mitigation~\cite{Hansen:2018osj}, new physics searches~\cite{Lillard:2019exp} and heavy-ion collisions~\cite{Afanasev:1994bf, Dremin:2007ph}.
There is also ongoing research on the formulation of quantum field theory using wavelets as  basis functions in canonical quantization~\cite{Havukainen:2000otj, Altaisky:2023byg, Altaisky:2015zca, Altaisky:2016ndx, Altaisky:2019dab,  Altaisky:2021hbq, Altaisky:2020dft, Polyzou:2020ifj, Brennen:2014iqu, Basak:2025hbx, Fries:2018pcd}.

Given that wavelet analysis allows for multiscale event decomposition, it is naturally suited to resolving energy-momentum flow patterns across multiple angular scales. 
In this study, we exploit this capability to construct a wavelet-based jet-reconstruction algorithm that also determines an effective jet radius dynamically from the event structure. Our approach differs from the earlier wavelet taggers of Refs.~\cite{Rentala:2014bxa, Monk:2014uza}. These works applied cuts on wavelet coefficients to suppress background, which removes soft particles from the event. We keep all particles: the \textit{Starlet} decomposition is exact, and thresholds are used only to identify structures in the level images. The same representation can therefore be used for quark-gluon and heavy-flavor tagging and for a per-jet determination of the jet radius.

This paper is organized as follows: in Section~\ref{sec:wavelets_intro} we review the basics of wavelet analysis;
in Section~\ref{sec:star_jets}  we introduce the \fastjet-seeded wavelet reconstruction and the wavelet tree, define the jet-morphology observables, and compare them with standard jet substructure observables in quark-gluon, heavy-flavor and boosted-object classification at RHIC and at the LHC; in Section~\ref{sec:conclusions} we summarize our results and discuss directions for our future studies. 
Appendix~\ref{app:blobs} describes the algorithm that identifies the boundaries of the jet substructure objects resolved by wavelet analysis and Appendix~\ref{app:tables} gives a detailed comparison of the accuracy of our taggers with that of taggers based on standard jet substructure observables.

\FloatBarrier
\section{Basics of wavelet analysis}
\label{sec:wavelets_intro}
This section introduces the wavelet analysis techniques needed to understand our results. 
Here we refrain from providing a detailed overview of the mathematical side of the wavelet formalism and, instead, concentrate on a few concrete examples which we use to demonstrate the deep connection between wavelets and physics.   
For the mathematical foundations of the wavelet formalism, see the lectures by Ingrid Daubechies~\cite{daubechies1992ten}, while a broad survey of applications of wavelet analysis can be found in Ref.~\cite{addison2017illustrated}.

\begin{figure}
  \centering
  \includegraphics[width=\textwidth]{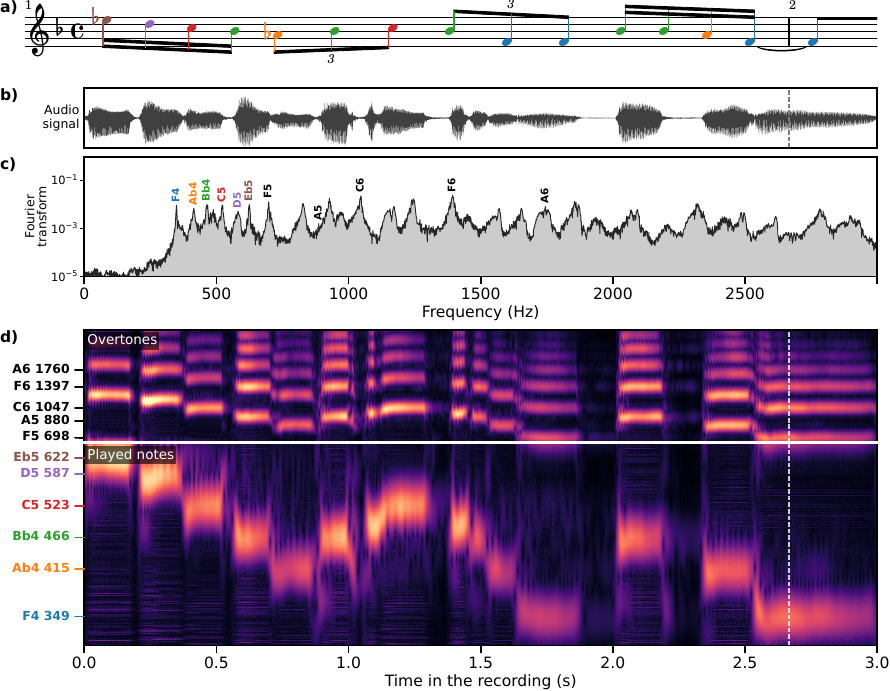}
  \caption{a) our transcription of the recording, engraved with LilyPond~\cite{Nienhuys:2003lilypond};  b) trumpet tune sample distributed with the librosa~\cite{librosa:data} package; c) Fourier transform of the audio signal as a function of frequency; d) the scalogram $|\mathcal{W}_x(a,b)|^{1/2}$, computed with the complex Morlet wavelet ($B=20$, $f_c=1$) and shown on a logarithmic frequency    scale. }
  \label{fig:sig_cwt}
\end{figure}

Consider an audio signal given as a function of time $x(t)$. 
The Fourier transform would turn that function into a new function of frequency $\tilde{x}(\omega)$.
For example, the Fourier transform of the audio recording of a music tune will result in a function with peaks approximately corresponding to played notes. 
However, since in the Fourier transform the time dependence is completely integrated out, we will not be able to identify the note values.
Since the Fourier transform destroys correlations between time and frequency, we can say \textit{which} notes are present in the signal but  not \textit{when} they occur. 
This problem is illustrated in Fig.~\ref{fig:sig_cwt}. 
In Fig.~\ref{fig:sig_cwt} a) we show the music score corresponding to the trumpet tune sample (signal as a function of time) in Fig.~\ref{fig:sig_cwt} b).
In Fig.~\ref{fig:sig_cwt} c) we show the  Fourier transform of the signal as a function of frequency.
Certain peak positions can be matched to the notes in the music score; however, the note values and the order in which they are played are lost.
The continuous wavelet transform (CWT) circumvents the limitations of Fourier analysis. 
The CWT of the signal $x(t)$ is defined as 
\begin{equation}
    \mathcal{W}_x(a, b) = \frac{1}{\sqrt{a}} 
    \int\limits^{+\infty}_{-\infty}  \hspace{-0.25cm} dt \,  x(t) \, \psi^\ast\left(\frac{t - b}{a}\right),
    \label{eq:cwt_def}
\end{equation}
where the function $\psi$ is called a mother wavelet, and the parameters $a$ and $b$ have the dimension of time and are responsible for the scaling and translation of the mother wavelet, respectively.
The mother wavelet function is required to have zero mean 
\begin{equation}
    \int\limits^{+\infty}_{-\infty}  \hspace{-0.25cm} dt \, \psi^\ast(t) = 0,
\end{equation}
and can be chosen in different ways. For example, the CWT in Fig.~\ref{fig:sig_cwt} d) was performed with the well-known complex Morlet wavelet
\begin{equation}
    \psi(t) = \frac{1}{\sqrt{\pi\,B}} \, e^{2 \pi i  f_c t} e^{-t^2 / B},
\end{equation}
which consists of the oscillating part $e^{2 \pi i  f_c t}$ (the frequency of oscillation is set by the parameter $f_c$) and the suppressing part $e^{-t^2 / B}$ (here $B$ is a constant), which localizes the mother wavelet within a finite time interval.
By setting different values of parameters $a$ and $b$ in Eq.~\eqref{eq:cwt_def}, we change the oscillation frequency of the mother wavelet (by varying $a$) and its position in time (by varying $b$).
Therefore, the convolution of the signal with the rescaled mother wavelet will be able  to resolve different signal structures localized at different moments in time.
The CWT returns a two-dimensional complex function $\mathcal{W}_x(a,b)$, the square root of whose modulus, $|\mathcal{W}_x(a,b)|^{1/2}$, as a function of time and frequency, is shown in \mbox{Fig.~\ref{fig:sig_cwt} d).}
The CWT preserves correlations between time and frequency and clearly distinguishes the bands corresponding to the individual notes of the phrase, as well as their localization in time.
It also resolves the overtones of the played notes, which are present in the signal but not shown in the music score.

To build scalograms as in Fig.~\ref{fig:sig_cwt} d), one has to vary the parameters $a$ and $b$ continuously, which may be inefficient from the computational point of view, especially for the analysis of multidimensional signals.
For two-dimensional signals (\textit{e.g.} two-dimensional histograms), it is more convenient to consider the discrete wavelet transform (DWT). 
Unlike the CWT case, the parameters $a$ and $b$ are taken on a discrete dyadic grid 
\begin{align}
    a &= 2^{-j}, \\
    b &= k\, 2^{-j},
\end{align}
and the whole signal is then represented by a finite sum
\begin{equation}
    x(t) = \sum\limits_k \, c_{0, k} \, \zeta_{0, k}(t) + 
           \sum\limits^{J-1}_{j=0} \sum\limits_{k} \, d_{j, k} \, \psi_{j, k}(t).
    \label{eq:dwt_def}
\end{equation}
The functions  $\zeta_{0, k}(t)$, $\psi_{j, k}(t)$ in Eq.~\eqref{eq:dwt_def} are obtained from 
\begin{align}
    \zeta_{j,k}(t) &= 2^{j/2} \, \zeta(2^j t - k), \label{eq:scale_func}\\
    \psi_{j,k}(t) &= 2^{j/2} \, \psi(2^j t - k), \label{eq:mother_wlt}
\end{align}
where $\zeta(t)$ and $\psi(t)$ are known as the scaling function and the mother wavelet, respectively, defining the DWT~\cite{Mallat:1989}.

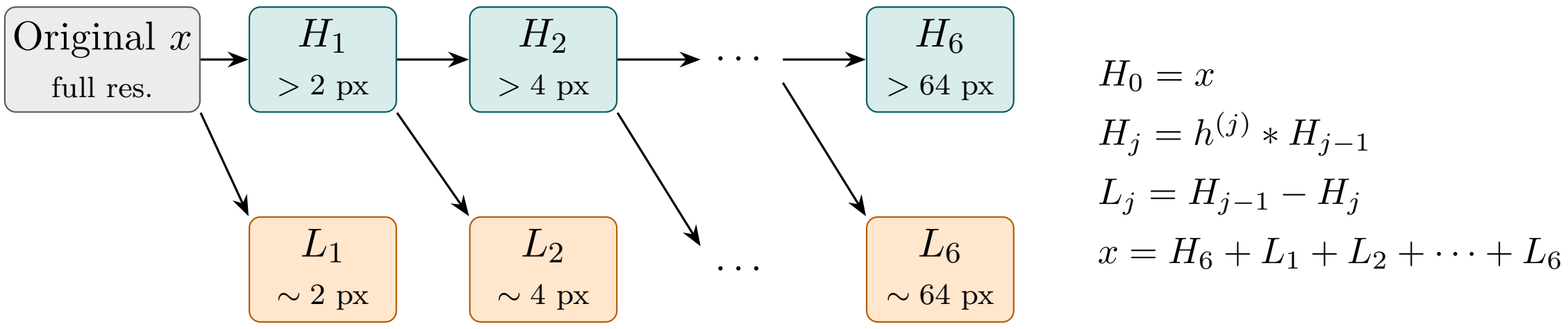
\begin{figure}[t]
  \centering
  \begin{tikzpicture}[
      box/.style = {draw, rounded corners=3pt, minimum width=14mm, minimum height=10mm, align=center, inner sep=2pt},
      O/.style   = {box, fill=gray!15,   draw=gray!70!black},
      A/.style   = {box, fill=teal!15,   draw=teal!70!black},
      D/.style   = {box, fill=orange!20, draw=orange!70!black},
      arr/.style = {-{Stealth[length=2mm]}, semithick}]
    \def\dx{2.1}
    \def\dy{2.0}
    \node[O] (O)  at (0,0)          {Original $x$\\[-2pt]{\scriptsize full res.}};
    \node[A] (A1) at (1*\dx,0)      {$H_1$\\[-2pt]{\scriptsize $>2$ px}};
    \node[A] (A2) at (2*\dx,0)      {$H_2$\\[-2pt]{\scriptsize $>4$ px}};
    \node    (Ad) at (2.9*\dx,0)    {$\cdots$};
    \node[A] (A6) at (3.8*\dx,0)    {$H_6$\\[-2pt]{\scriptsize $>64$ px}};
    \node[D] (L1) at (1*\dx,-\dy)   {$L_1$\\[-2pt]{\scriptsize $\sim 2$ px}};
    \node[D] (L2) at (2*\dx,-\dy)   {$L_2$\\[-2pt]{\scriptsize $\sim 4$ px}};
    \node    (Ld) at (2.9*\dx,-\dy) {$\cdots$};
    \node[D] (L6) at (3.8*\dx,-\dy) {$L_6$\\[-2pt]{\scriptsize $\sim 64$ px}};
    \foreach \p/\a/\d in {O/A1/L1, A1/A2/L2, A2/Ad/Ld, Ad/A6/L6} {
      \draw[arr] (\p) -- (\a);
      \draw[arr] (\p.south east) -- (\d.north west);
    }
    \node[font=\small, align=left, anchor=west] at (4.45*\dx, -0.5*\dy)
      {$H_0 = x$\\[1mm] $H_j = h^{(j)} * H_{j-1}$\\[1mm] $L_j = H_{j-1} - H_j$\\[1mm]
       $x = H_6 + L_1 + L_2 + \dots + L_6$};
  \end{tikzpicture}
  \caption{The \textit{Starlet} decomposition with $J=6$ levels. Each approximation $H_{j-1}$ is smoothed with the dilated
    B3-spline filter $h^{(j)}$ into the next approximation $H_j$ (top row); the difference between the two is the
    detail level $L_j$ (bottom row), which contains the structures of about $2^j$ pixels. All levels have the full
    resolution of the original image, which is recovered as the sum of $H_6$ and all detail levels.}
  \label{fig:starlet_scheme}
\end{figure}

We use a modified version of the DWT algorithm called \emph{Starlet}~\cite{Starck:2007uwt,Starck:2006book,
Starck:2010sparse}, the isotropic undecimated (stationary) wavelet transform computed with the \emph{\`a trous} (``with holes'') algorithm~\cite{Holschneider:1989,Shensa:1992}.
The \emph{Starlet} workflow is schematically explained in Fig.~\ref{fig:starlet_scheme}.
Starting from the original image $x = H_0$, the \textit{Starlet} produces a sequence of decompositions of the image into large-scale $H_j$ and small-scale $L_j$ images.
For example, at the first stage the \textit{Starlet} splits the original image into two parts, $H_1=h^{(1)}\ast H_0$ and $L_1=H_0-H_1$, where the operator $h^{(1)}$ is known as the low-pass filter.
After the first iteration of the \textit{Starlet} algorithm we obtain the image $H_1$, which contains the large-scale structures with the \mbox{size $>2\,{\rm px}$} present in the original image, and the level image $L_1$, which resolves small-scale  structures of the size $\sim 2 \, {\rm px}$.
The  outcome of such decomposition is shown in Fig.~\ref{fig:starlet_flower}, where \mbox{Fig.~\ref{fig:starlet_flower} a)} shows the original image $H_0$ and Fig.~\ref{fig:starlet_flower} b) shows its  small-scale features extracted at the first decomposition stage. 
This procedure can be iteratively applied to $H_1$, $H_2$ and so on, see Fig.~\ref{fig:starlet_scheme}.
At each stage we apply the low-pass filter $H_j=h^{(j)} \ast H_{j-1}$ and get $L_j=H_{j-1}-H_j$, where $H_{j}$ contains features with the size $> 2^{j} \, {\rm px}$ and $L_{j}$ contains features of the size $\sim 2^{j} \, {\rm px}$.
The procedure can be repeated until the desired separation between large-scale features and small-scale features is reached or until one hits the limit dictated by the size of the original image.
At the end one gets the coarse image $H_J$
containing the largest features of the original image and a set of images $L_j$ resolving different levels. 
The sum of $L_j$ is given in Fig.~\ref{fig:starlet_flower} d) and represents a higher-contrast version of the original image in Fig.~\ref{fig:starlet_flower} a)\footnote{There are different image processing techniques that increase the image contrast. In our case \mbox{Fig.~\ref{fig:starlet_flower} d)} looks like a high-contrast version of Fig.~\ref{fig:starlet_flower} a) because it contains only small-scale features of the original image kept by the $L_1$-$L_6$ \textit{Starlet} levels.}. 
The coarsest approximation $H_6$ of the original image is given in   Fig.~\ref{fig:starlet_flower} e).
Note that the \textit{Starlet} decomposition is exact, meaning that the original image is recovered 
from a simple finite sum $H_0=H_6 \,+\, \sum\limits^6_{j = 1} L_j$.

 \newcommand{\starletpanel}[2]{%
    \begin{minipage}[t]{0.32\linewidth}\centering
      \includegraphics[width=\linewidth]{figures_updated/starlet_flower_#1.pdf}\\[1pt]{\small #2}
    \end{minipage}}

\begin{figure}[t]
  \centering
  \starletpanel{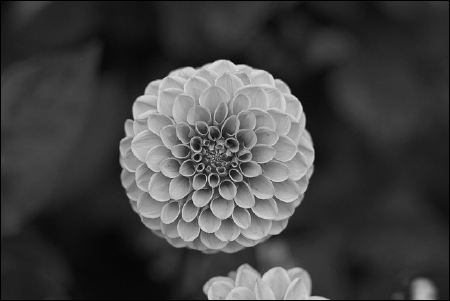}{(a) Original image $x$}\hfill
  \starletpanel{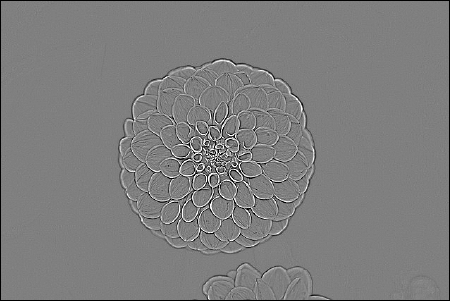}{(b) $L_1$ (gain $4\times$)}\hfill
  \starletpanel{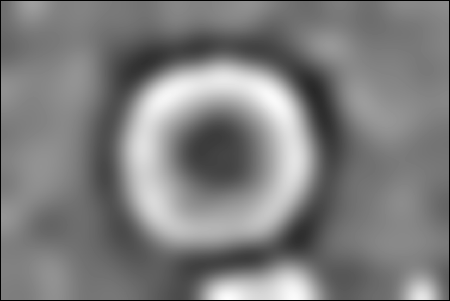}{(c) $L_6$ (gain $3\times$)}\\[2mm]
  \starletpanel{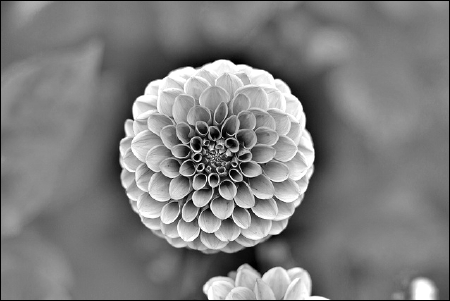}{(d) $L_1+\ldots+L_6$ (gain $1.5\times$)}\hspace{0.02\linewidth}
  \starletpanel{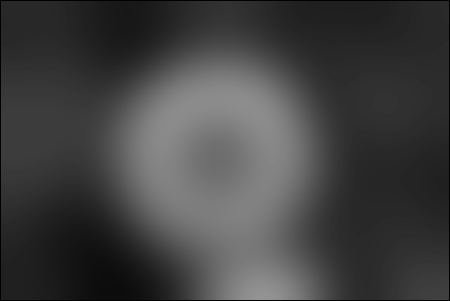}{(e) $H_6$}
  \caption{\textit{Starlet} decomposition of a $427\times640$-pixel grayscale image of a dahlia distributed with the scikit-learn~\cite{Pedregosa:2011ork} library:
    (a) The original image; (b) the finest level image $L_1$, which contains the structures of about 2 pixels;
    (c) the level image $L_6$, which contains the structures of about 64 pixels; (d) the sum of all levels images
    $L_1+\ldots+L_6$, which contains the small-scale structures; (e) the coarse approximation $H_6$, which contains
    the structures larger than about 64 pixels.  The gain in a panel title is the factor by which its intensity is
    multiplied for display.}
  \label{fig:starlet_flower}
\end{figure}

A similar decomposition could be obtained with other DWT techniques. 
However, the traditional two-dimensional DWT~\cite{Mallat:1989} is less suited to physics applications: it is
built from separable one-dimensional filters and gives three detail images per level (horizontal, vertical and
diagonal), so that it does not respect the isotropy of the plane. 
It is also decimated: its coarse levels contain fewer coefficients, which breaks the translation invariance, so that the resulting decomposition changes when the image is shifted.
This issue is especially problematic for applications of wavelet analysis in astronomy, where image shifts naturally occur due to pointing and dithering of the telescope. 
The \textit{Starlet} algorithm was designed specifically to address these issues.
Unlike the standard DWT, it gives one isotropic image per level at the full
resolution, so that a level corresponds to a fixed angular scale wherever a structure lies in the image.

As illustrated by the multiscale decomposition of the flower image in Fig.~\ref{fig:starlet_flower}, wavelet analysis is a powerful tool, which we exploit throughout this paper.
The outcome of every high-energy collision can be mapped onto a two-dimensional discrete $\eta$-$\phi$ plane, where the pixel size is set by the detector granularity.
In the next section we demonstrate how the wavelet analysis of such images allows one to reconstruct jets, study their substructure and dynamically determine jet radii. 

\FloatBarrier

\section{Wavelet-based jet reconstruction algorithm}
\label{sec:star_jets}
\subsection{\texorpdfstring{Reconstruction}{Reconstruction}}
\label{sec:reco}
We now apply the techniques from Section~\ref{sec:wavelets_intro} to jet  substructure physics.
First, we  simulate the outcome of a high-energy proton-proton collision at the hadron level  using the \pythia~8.318~\cite{Bierlich:2022pfr} Monte Carlo event generator.
We consider two benchmark setups corresponding to  RHIC and LHC collision energies and pseudorapidity detector coverage.
At RHIC we use \mbox{$\sqrts=200\GeV$} and the Detroit tune~\cite{Aguilar:2021sfa}, accepting particles with $|\eta|<1.1$ and jet axes with $|\eta|<0.7$. At the LHC we use $\sqrts=13.6\TeV$ and the Monash 2013 tune~\cite{Skands:2014pea}, with $|\eta|<2.5$ for particles and $|\eta|<1.5$ for jets.

We  start by running the standard \akt{} jet reconstruction algorithm~\cite{Cacciari:2008gp} to identify \akt{} jets using the \fastjet library~\cite{Cacciari:2011ma}.
As \fastjet input we take visible final-state particles with $\pT>0.1\GeV$. 
For the RHIC setup we use \akt{} jets with $\Rseed=0.4$ and $\pT>3\GeV$. At the LHC we use \akt{} jets with $\pT>5\GeV$ for $\Rseed=0.4$ and $\pT>50\GeV$ for $\Rseed=0.8$.
The axes of reconstructed \akt{} jets are used later as ``seeds'' to start the wavelet-based jet analysis.

After identifying the \akt{} jet seeds we put the event on an $(\eta,\phi)$ grid.
The grid cells are $0.02$ wide in $\eta$ and $2\pi/314\simeq0.02$ wide in the periodic coordinate $\phi$. 
Each cell in the $(\eta,\phi)$ plane holds the scalar sum of the transverse momenta of the particles it contains.
After projecting the whole event onto the $(\eta,\phi)$ plane, we draw a disc of radius $2\Rseed$ around each \akt{} seed.
In the following we will use the particles inside each of these discs as input for our wavelet analysis\footnote{
To apply the \textit{Starlet} algorithm we place each disc with $\dR=\sqrt{(\Delta\eta)^2+(\Delta\phi)^2}<2\Rseed$ around a seed into a square with side length $4\Rseed$ ($80\times80$ cells for $\Rseed=0.4$ and $160\times160$ for $\Rseed=0.8$). The particles inside the square but with $\dR\geq2\Rseed$ are discarded from our analysis.}.
If a disc around an \akt{} seed extends beyond the acceptance of the ($\eta, \phi$) plane, we fill its unobserved part with zeros.
This is less relevant for the LHC and more relevant for the RHIC setup due to the small $\eta$ coverage.
The wavelet analysis therefore uses the observed part of the jet without extrapolating its momentum.

\begin{figure}[tbp]
\centering
\includegraphics[width=\textwidth]{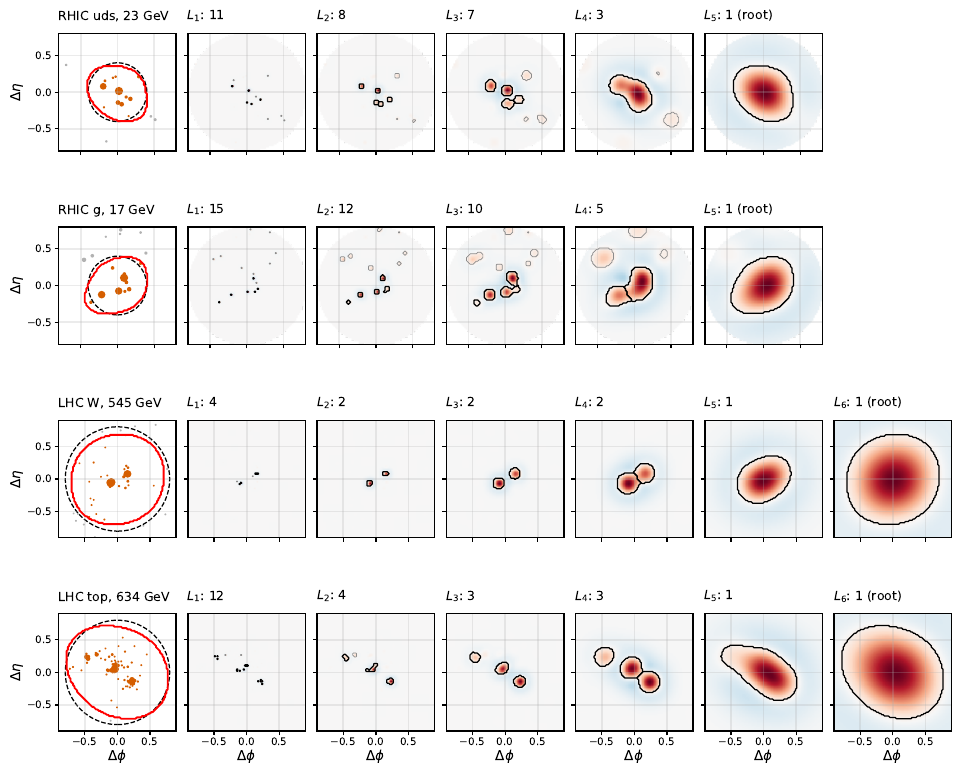}
\caption{Particle maps and \textit{Starlet} detail images for a light-quark and a gluon jet at RHIC (two upper rows), and a hadronic W and top jet at the LHC (two lower rows). In the left column, orange particles belong to the wavelet jet, the red line outlines its footprint and the dashed circle shows the seed radius. In the detail images red and blue denote positive and negative coefficients. Black contours belong to the jet tree and gray contours mark other blobs. Each heading gives the level and the total blob count in the disc.}
\label{fig:displays}
\end{figure}

Similarly to the analysis shown in Fig.~\ref{fig:starlet_flower}, we apply multilevel wavelet decompositions to each disc of radius $2\Rseed$ centered on the \akt{} seeds, which yields a series of level images as in Fig.~\ref{fig:displays}.
The decomposition starts with the level image $L_1$, which resolves the smallest structures approximately corresponding to final-state particles.
The next level image $L_2$ starts to resolve larger structures which appear as blobs of irregular shape. 
Each blob is a collection of pixels, colored according to their values: blue for negative, white for close to zero and red for positive values.
With each coarser level image $L_j$, the size of the structures resolved by \textit{Starlet} increases until at some point different large-scale structures merge into a single blob.
The boundary of each blob is identified using the computer-vision algorithm by Chazal \textit{et al.}~\cite{Chazal:2013tomato, Edelsbrunner:2002persistence}.
In this approach, each level image is seen as a landscape where the height of each pixel is set by its value in $L_j$.
Each peak in $L_j$ forms a blob if its
topographic prominence, \textit{i.e.} its height above the highest saddle that connects it to higher terrain, is at least $\tau_j=\kappa\max L_j$. The maximum is taken over the pixels inside the $2\Rseed$ disc around each seed, and the dimensionless parameter $\kappa=0.05$ controls the sensitivity to small peaks.
Since the maximum is taken separately for each seed, a soft jet is not suppressed by a harder jet elsewhere in the
event. The parameter $\kappa$ is a technical parameter of the segmentation: it only decides which fluctuations of a level
image count as separate structures and, unlike the jet radius, it does not set an angular scale. 
The tagging results depend only weakly on $\kappa$. More details can be found in Appendix~\ref{app:blobs}.
Even a point deposit appears as a patch of finite width after the \textit{Starlet} transform. To measure that width,
we put one particle in the central pixel of an empty image. At each level $j$ we apply the same rule as for a jet. We find the peak and count the connected pixels assigned to it with $L_j\geq\tau_j$. The fraction $\kappa=0.05$
is fixed, and the threshold $\tau_j$ is recalculated from the maximum of each level image. The counted pixels
have total area $A_1(j)$. We call $R_1(j)=\sqrt{A_1(j)/\pi}$ the radius of a circle with that area.
We choose the \emph{finding level} $\jf$ where $R_1(j)$ is closest to $\Rseed$.
This gives $\jf=5$ ($R_1=\RoneStarFive$) for $\Rseed=0.4$, and $\jf=6$ ($R_1=\RoneStarSix$) for $\Rseed=0.8$. The finding
level is fixed for each $\Rseed$ and does not depend on the event. In the event image the blob at $\jf$ that contains the
pixel of the seed axis is the \emph{root} of the jet. It can contain one or many particles, and other blobs can be
present in the same image. If no blob contains the seed-axis pixel, we use the nearest blob with a pixel within $0.3\Rseed$ of the axis. Seeds with no such match are excluded. If two seeds share a root, we try successively finer levels. If they remain unresolved at $L_1$, only the higher-$\pT$ seed is retained.

\begin{figure}[tbp]
\centering
\includegraphics[width=\textwidth]{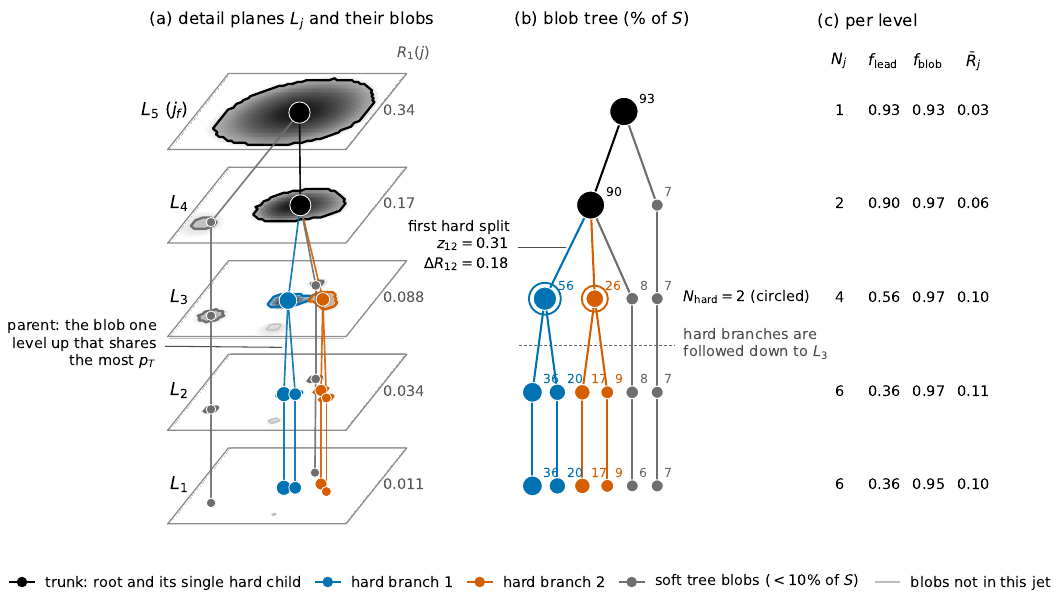}
\caption{One RHIC jet ($\pT=22\GeV$, $\Rseed=0.4$) resolved across five scales. (a) Blob outlines and links between adjacent detail images. (b) The same tree with node labels giving the percentage of footprint $\pT$. Circles mark the two hard branches resolved at $L_3$. (c) Blob counts, momentum fractions and mean distances from the wavelet axis at each level.}
\label{fig:tree}
\end{figure}

Starting from the root we build the \emph{wavelet tree} of the jet, illustrated in Fig.~\ref{fig:tree}. Each blob
at a level $j<\jf$ is linked to one blob at level $j+1$, its \emph{parent}: among the blobs at level $j+1$ that overlap
with it, the one with which it shares the largest transverse momentum, \textit{i.e.}\ the largest scalar $\pT$ sum of the cells
common to both. The root and all blobs linked to it, directly or through other blobs, form a coarse-to-fine tree, and
we call them the \emph{tree blobs}.

The \emph{footprint} $F$ of the jet is the set of image cells covered by its tree blobs. The particles in the footprint define the jet. Its
four-momentum is the four-vector sum of all these particles, $p^\mu_F=\sum_{i\in F}p_i^\mu$, as in the E-scheme of \fastjet{}, and the jet mass is its invariant mass. For angular distances we use the \emph{wavelet axis}
$(\eta_F,\phi_F)$, the mean position of the same particles weighted by their transverse momenta. Writing
$S=\sum_{i\in F}p_{T,i}$, we take $\eta_F=\sum_{i\in F} p_{T,i}\,\eta_i/S$ and
$\phi_F=\phi_{\rm seed}+\sum_{i\in F} p_{T,i}\,\Delta\phi_{i,\rm seed}/S$ modulo $2\pi$, where $\Delta\phi$ is the signed
shortest azimuthal difference. The seed axis only defines the disc, while the wavelet axis follows the reconstructed
momentum flow.

\begin{figure}[tbp]
\centering
\includegraphics[width=\textwidth]{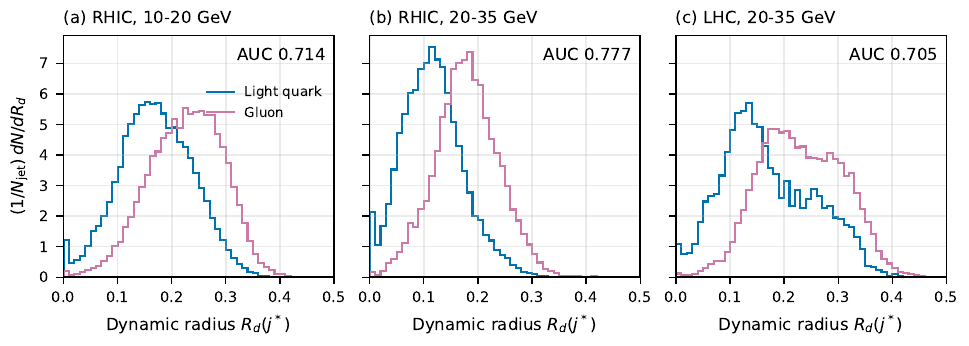}
\caption{Distributions of the dynamic radius $\Rd$, Eq.~\eqref{eq:rd}, for light-quark ($u,d,s$) and gluon jets in bins of jet $\pT$: (a) RHIC, $10$-$20\GeV$; (b) RHIC, $20$-$35\GeV$; (c) LHC,
$20$-$35\GeV$. Each distribution is normalized to the cross section of its class. The AUCs use the quark class of the tagging study, which also includes charm and bottom, with the kinematic weighting of Section~\ref{sec:classify}.}
\label{fig:radial}
\end{figure}

The finding level identifies the jet at a fixed scale, while the jet radius can be determined dynamically. With each coarser level image, the structures in the disc merge, and the transition between a level image with several blobs and a
level image containing a single blob defines a natural stopping condition. We call the finest level at which the whole
disc forms a single blob the \emph{single-blob level} $\js$, and denote the area of that blob by $A(\js)$. To measure the area in excess of the point response,
we subtract the single-particle area at the same level. The radius of a circle with the remaining area is
\begin{equation}
\Rd=\sqrt{\frac{\max\{A(\js)-A_1(\js),\,0\}}{\pi}}\,.
\label{eq:rd}
\end{equation}
A single point deposit therefore gives $\Rd=0$\footnote{When two jet footprints claim the same cell, we divide the prominence of each root peak by the maximum of its own level image.
We assign all particles in the cell to the jet with the larger ratio, so each particle is counted once. The area subtraction corrects the measured jet radius for the finite width that the wavelet transform gives even a single particle.}.
Figure~\ref{fig:radial} shows the distributions of $\Rd$ for light-quark and gluon jets at RHIC with $p_T = 10$-$20\GeV$ (a) and $20$-$35\GeV$ (b), and at the LHC with $p_T=20$-$35\GeV$ (c). In all three panels quark jets have smaller dynamic
radii than gluon jets, in line with the expectation from QCD that gluons radiate more and at wider angles: at RHIC,
$10$-$20\GeV$, the quark distribution peaks at $\Rd\approx0.15$ and the gluon distribution at $\Rd\approx0.22$. With
increasing transverse momentum both distributions move to smaller radii and become narrower (b), as the radiation of
harder jets is more collimated. At the LHC (c) both distributions extend to larger radii, which we attribute to the larger
underlying event at the higher collision energy, and the two classes overlap more. A single cut on $\Rd$ separates them with the areas under the ROC curve (AUCs), computed for the quark class that includes charm and bottom jets, given in the panels, $\SvAucRHICRdB$ and $0.777$ at RHIC and $\SvAucLHCaRdB$ at the LHC. This separation is of the same order as that of the
jet angularities in our earlier RHIC study~\cite{Yang:2024awm}: for dijets with leading and subleading jet momenta above
$30$ and $20\GeV$, an angularity cut that kept $85\%$ of the gluon jets accepted $43\%$ of the quark jets, while at the
same gluon efficiency a cut on $\Rd$ accepts $47\%$ of the quark jets in our $20$-$35\GeV$ RHIC bin. We do not aim to use
$\Rd$ as a standalone discriminator. However, the fact that, in our approach, quark jets are more collimated and gluon jets are more spread
out shows that the dynamic jet radius captures the different emission and fragmentation patterns of quarks and gluons.
In Section~\ref{sec:morph} we define a set of jet-morphology observables that exploit this multiscale information more
fully and allow for more efficient tagging.

\subsection{\texorpdfstring{Jet morphology}{Jet morphology}}
\label{sec:morph}
We now take a closer look at the outcome of the algorithm shown in Fig.~\ref{fig:displays}.
Its first two rows show a light-quark and a gluon jet at RHIC: the first plot in each row shows the particles of
the jet, and the subsequent plots show the \textit{Starlet} detail levels.
At $L_1$ the algorithm resolves 11 and 15 blobs for the quark and the gluon jet, respectively.
The number of resolved blobs decreases when we go to  coarser levels until the algorithm stops resolving individual substructures, which for these two jets happens at the $L_5$ level.
The number of blobs resolved for the gluon jet in Fig.~\ref{fig:displays} is consistently larger than the number of blobs resolved for the quark jet.
As we shall demonstrate later, the difference in the number of blobs between quark and gluon jets is not a simple coincidence but a reflection of the well-known fact that quarks and gluons have different QCD emission and fragmentation patterns, which lead to different distributions of particles inside quark and gluon jets, see Ref.~\cite{Marzani:2019hun}.

Our wavelet-based analysis highlights not only the differences between quark and gluon jets but, as we demonstrate
below, also allows one to resolve the prongs inside jets originating from hadronic decays of boosted heavy particles. To
see this, consider the wavelet decomposition of two representative LHC jets shown in the third and fourth rows of  Fig.~\ref{fig:displays}. The traditional prong-identification method was proposed in Ref.~\cite{Butterworth:2008iy}, where it was shown that a boosted\footnote{By ``boosted'' we mean a particle with a transverse momentum much larger than its mass.} heavy particle decaying hadronically results in a jet containing subjets (prongs) separated by the angle $\theta \approx 2 m / \pT$; a survey of prong-finding methods can be found in Ref.~\cite{Marzani:2019hun}.
For example, in the third row of Fig.~\ref{fig:displays} we show  the LHC jet originating from the hadronic decay $\mathrm{W} \rightarrow q + \bar{q}$ that leads to the formation of two prongs inside the \akt{} jet.
In the event display one can identify two hard particles and many soft particles scattered around.
To draw conclusions from the event display, one needs to find out how these soft particles are related to the hard prongs.
In our approach, this can be achieved by considering the level images of the wavelet decomposition of the jet.
The level images are shown in the third row of Fig.~\ref{fig:displays}.
The levels $L_2$-$L_4$ clearly resolve the two-prong structure of the jet.
A similar technique can be applied to more complicated decays such as
$t \rightarrow b + \mathrm{W} \rightarrow b + q + \bar{q}$ as presented in the fourth row of Fig.~\ref{fig:displays}.
The levels $L_3$-$L_4$ clearly distinguish the three-prong structure: one prong from the $b$ quark produced in the decay $t \rightarrow b + \mathrm{W}$ and two more prongs from the subsequent decay $\mathrm{W} \rightarrow q + \bar{q}$.

The level images in Fig.~\ref{fig:displays} thus allow the prong structures and the differences between quark- and gluon-initiated jets to be clearly seen with the naked eye.
To exploit this result, we define a set of jet-morphology observables listed in Table~\ref{tab:observables}.
They are computed from the \emph{wavelet tree} of the jet, illustrated in Fig.~\ref{fig:tree}, at each level $j$
up to the finding level and from the tree blobs only, so that they describe the jet itself and not its surroundings.
They fall into three groups.

\emph{Multiplicity and momentum sharing.} At each level, $N_j$ counts the tree blobs. It tests whether radiation
that appears as one object at a coarse scale resolves into several concentrations at a finer scale, and is the analogue
of a subjet multiplicity at an angular resolution of about $2^j$ cells; gluon jets, with their larger color charge, are
expected to resolve into more blobs. For a tree blob $b$, $s_b=\sum_{i\in b}p_{T,i}$ is the scalar sum of the transverse momenta
of particles in its assigned cells in the original image.
Then
$\flead(j)=\max_b s_b/S$ and $\fblob(j)=\sum_b s_b/S$. A large leading fraction indicates one dominant core, as in a
quark jet with a hard leading hadron. A large total fraction with a smaller leading fraction indicates that several
blobs share the momentum.

\emph{Angular extent.} To describe the angular distribution, we locate each blob at the centroid of its cells,
weighted by their original transverse momenta. The observable \mbox{$\bar R_j=\sum_b s_b\,\dR(b,F)/\sum_b s_b$} is the mean
distance $\dR=\sqrt{(\Delta\eta)^2+(\Delta\phi)^2}$ of those centroids from the wavelet axis, the analogue of a jet
angularity at that scale. The equivalent radius $R_{\rm lead}(j)=\sqrt{A_{\rm lead}(j)/\pi}$ of the leading blob and the
total blob area $\mathcal A_j$ distinguish broad individual structures from compact structures located far apart.
Across levels, $\js$ and $\Rd$ describe when the whole disc becomes one structure and how large it is. The footprint
containment radius $\Rsix$ instead encloses $68\%$ of $S$ about the wavelet axis.

\emph{Hard splittings and prongs.} At each level we rank the blobs by $s_b$, with $s_1$ the largest sum and $s_2$ the second largest. For these two blobs,
$z_{12}(j)=s_2/(s_1+s_2)$ and
$\dR_{12}(j)$ quantify the balance and separation of two cores, in analogy with the groomed momentum fraction $z_g$ and
angle $R_g$ of a declustering~\cite{Larkoski:2014wba}. To resolve hard decay prongs we follow the tree down to $L_3$ and count the terminal
branches carrying at least $10\%$ of $S$. This gives the number of hard branches $\Nhard$, which we expect to be two for
a W boson and three for a top quark, and, at the first split with two hard children, the corresponding $z_{12}$ and
$\dR_{12}$. For boosted jets we also use the invariant masses of the full footprint and of the particles in the two or
three leading branches, which approximate the mass of the decaying particle and, for top quarks, that of the W boson.
Figure~\ref{fig:tree} illustrates one such split, and Table~\ref{tab:observables} collects the definitions. In total the
jet-morphology set has $43$ inputs for $\Rseed=0.4$ and $54$ for $\Rseed=0.8$.\footnote{Eight observables per level and six tree-wide observables give $8\times5+6=46$ candidate inputs for $\Rseed=0.4$. For $\Rseed=0.8$, six levels and three additional masses give $8\times6+6+3=57$.
At the finding level $\jf$, the tree contains only its root, so $N_{\jf}=1$ and the two-blob observables $z_{12}(\jf)$ and $\dR_{12}(\jf)$ are undefined. Dropping these three inputs leaves 43 and 54, respectively. The tree-wide $z_{12}$ and $\dR_{12}$ measured at the first hard split are retained.}

\begin{table}[t]
\centering
\caption{Jet-morphology observables used at both energies; the branch masses are used only in the boosted-jet benchmark. Tree blobs are the root and its descendants, restricted to the pixels the jet owns; $S$ is the scalar $\pT$ sum of the footprint particles.}
\label{tab:observables}
\small
\begin{tabular}{lp{11cm}}
\toprule
observable & definition \\ %

\midrule
$N_j$ & number of tree blobs at level $j$ \\
$\flead(j)$ & $\pT$ fraction of the leading tree blob at level $j$ \\
$\fblob(j)$ & $\pT$ fraction in all tree blobs at level $j$ \\
$\bar R_j$ & $\pT$-weighted mean distance of the tree blobs from the wavelet axis at level $j$ \\
$R_{\mathrm{lead}}(j)$ & radius $\sqrt{\mathrm{area}/\pi}$ of the leading tree blob at level $j$ \\
$\mathcal{A}_j$ & total area of the tree blobs at level $j$ \\
$z_{12}(j)$, $\dR_{12}(j)$ & momentum sharing and separation of the two leading tree blobs \\
$z_{12}$, $\dR_{12}$ & the same at the first hard split of the tree \\
$\js$ & finest level at which the local disc is a single blob \\
$\Rd(\js)$ & dynamic radius, Eq.~\eqref{eq:rd} \\
$\Rsix$ & radius containing $68\%$ of the footprint $\pT$ (particles) \\
$\Nhard$ & number of resolved hard branches ($\ge0.1\,S$, to $L_3$) \\
$m$, $m_{2\mathrm{br}}$, $m_{3\mathrm{br}}$ & footprint mass; mass of the two and three leading branches \\
\bottomrule
\end{tabular}
\end{table}

\subsection{\texorpdfstring{Classification}{Classification}}
\label{sec:classify}
In order to check how well jet-morphology observables 
capture the known physics, we compare them against standard jet substructure observables in several classification
problems: quark against gluon jets, light- against heavy-flavor jets and charm against bottom jets with $\Rseed=0.4$ at RHIC and at the LHC,  and boosted W bosons and top quarks against QCD jets and against each other with $\Rseed=0.8$ at the LHC. 

As benchmarks, for $\Rseed=0.4$ jets we use seven well-known observables computed from the \akt{} constituents\footnote{In practice we use the particles within $\dR<\Rseed$ of the seed axis, which coincide with the constituents for most jets; computing the observables from the constituents themselves changes the AUCs by less than $0.002$.}, which are sensitive mainly to the color charge and the flavor of the initiating parton: the constituent multiplicity~\cite{Gallicchio:2011xq, Larkoski:2014pca}, \mbox{$p_T^D=\sqrt{\sum_i p_{T,i}^2}/\sum_i p_{T,i}$~\cite{CMS:2013kfa},} the jet angularities $\lambda_{1/2}$, $\lambda_1$ and $\lambda_2$~\cite{Almeida:2008yp, Berger:2003iw, Larkoski:2014pca}, and the \softdrop momentum sharing $z_g$ and groomed jet radius $R_g$ ($z_{\rm cut}=0.1$, $\beta=0$)~\cite{Larkoski:2014wba, Larkoski:2015lea}, obtained by reclustering the constituents with the Cambridge/Aachen algorithm~\cite{Dokshitzer:1997in,Wobisch:1998wt} and following the harder branch.

For the two- and three-prong identifications we work with $\Rseed=0.8$ jets and as benchmarks we consider five observables sensitive mainly to the prong structure: the \softdrop (mMDT, $\beta=0$, $z_{\mathrm{cut}}=0.1$)~\cite{Dasgupta:2013ihk,
Larkoski:2014wba} mass, $N$-subjettiness $\tau_{21}$ and $\tau_{32}$ (exclusive-$k_T$ axes, $\beta=1$)~\cite{Thaler:2010tr,Thaler:2011gf}, and the energy-correlation ratios $C_2$ and $D_2$ ($\beta=1$)~\cite{Larkoski:2013eya,Larkoski:2014gra}. Adding the $N$-prong finders $N_2$ and $N_3$~\cite{Moult:2016cvt}, built from generalized energy correlation functions, raises the AUCs by at most $0.007$.

For the discrimination we use gradient-boosted trees~\cite{Friedman:2001gbm, Friedman:2002sgb, Roe:2004na, Chen:2016btl} and a Fisher discriminant~\cite{Fisher:1936lda, Cogan:2014oua, CLEO:1995tdz}.
Each set of observables is given to the same classifier, and we compare the AUCs. The classifier (for the trees
XGBoost~\cite{Chen:2016btl} with $400$ trees of depth $5$, learning rate $0.08$ and subsampling $0.8$) is trained on half
of the events and the AUC is measured on the other half. Signal and background enter with equal total weight, and within
each $\pT$ bin the background jets are reweighted to the $\pT$ and $|\eta|$ distribution of the signal. The classifiers
are thus trained on the shapes of the signal and background distributions, and not on differences in their cross
sections or $\pT$ spectra. Observables that are undefined for a jet, such as $\dR_{12}$ for a jet without a hard split,
are passed to the trees as missing values and set to zero for the Fisher discriminant, and inputs that are constant on
the training half are dropped. The uncertainty of an AUC combines in quadrature the spread over 100 bootstrap
resamplings of the test events and, for the sets without tag inputs, the spread over three different random splits of
the events into training and test halves\footnote{We also estimate the uncertainty due to the Monte Carlo modeling by applying our classifier, trained on \pythia events, to events simulated with the \herwig{}~7.3.0 event generator~\cite{Bahr:2008pv, Bellm:2015jjp, Bewick:2023tfi}.
The difference in AUC values obtained with \pythia and \herwig{} inputs is quoted as a separate uncertainty and is given in Table~\ref{tab:classify} 
of Appendix~\ref{app:tables}.}.
For the $\Rseed=0.4$ flavor comparisons without the vertex-tag inputs introduced below, a linear combination of the
observables gives nearly the same AUC as the boosted trees. For boosted jets the trees gain $0.02$-$0.05$ in AUC
(Table~\ref{tab:classify}). A tree can select a mass window by placing a cut on each side of the signal peak.
We therefore use the trees as the measure of the information content and the Fisher
discriminant as a linear reference. 

\begin{figure}[tbp]
\centering
\includegraphics[width=\textwidth]{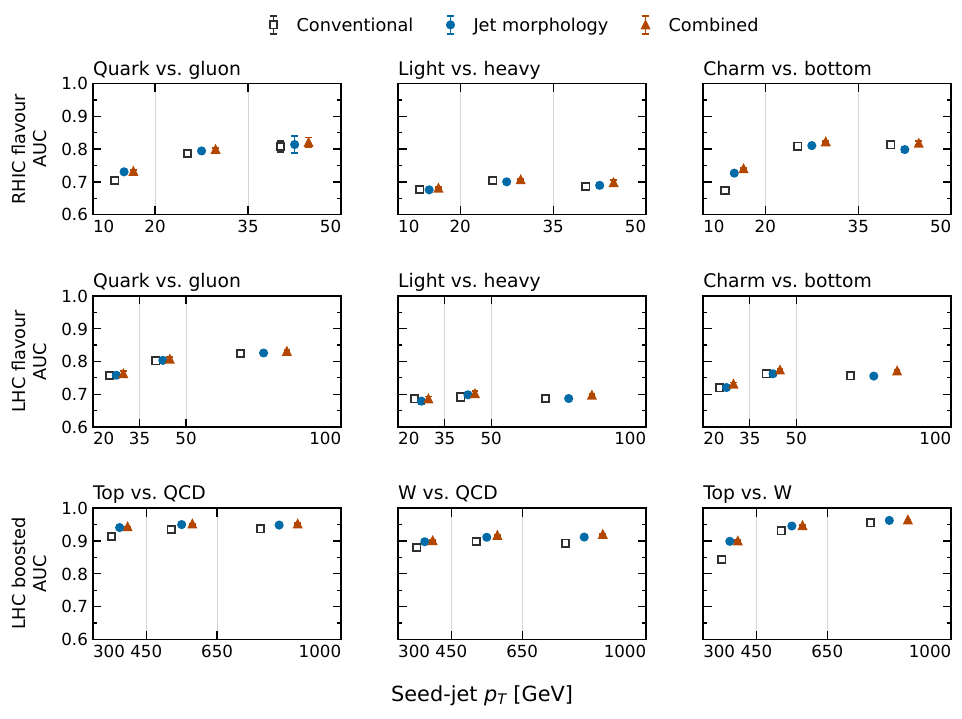}
\caption{AUC of the gradient-boosted trees against the seed-jet transverse momentum for the conventional observables
(open squares), the jet-morphology observables (circles) and both combined (triangles). Upper and middle rows: quark vs.
gluon, light vs. heavy and charm vs. bottom jets with $\Rseed=0.4$ at RHIC and at the LHC, respectively, trained and tested in each
bin. Lower row: top and W jets against QCD jets and against each other with $\Rseed=0.8$, trained on
$300$-$1000\GeV$ and tested in each bin. Error bars show the statistical uncertainties.}
\label{fig:auc}
\end{figure}

\begin{figure}[tbp]
\centering
\includegraphics[width=\textwidth]{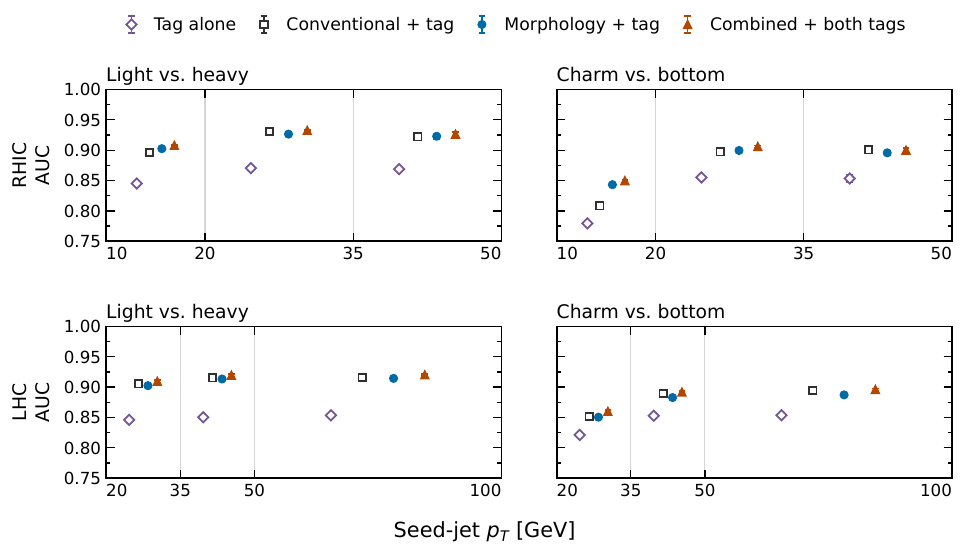}
\caption{AUC against the seed-jet transverse momentum for light vs. heavy and charm vs. bottom jets with
$\Rseed=0.4$ at RHIC and at the LHC: the vertex-tag inputs alone (diamonds), the conventional observables with the tag
(open squares), the jet morphology with the tag (circles) and both sets with the tags of the \akt{} and the wavelet jets
(triangles).}
\label{fig:vertex}
\end{figure}

In Fig.~\ref{fig:auc} we show the classification performance we obtained using three different sets of discriminating features, as a function of the seed-jet transverse momentum: conventional observables only, jet-morphology observables only and a combination of both. Figure~\ref{fig:vertex} shows the performance obtained when they are combined with heavy-hadron
vertex-tag inputs (perfect vertexing). The AUC values for the bins discussed below are listed in
Tables~\ref{tab:classify} and~\ref{tab:benchmark} in Appendix~\ref{app:tables}. A jet is vertex-tagged if a weakly decaying charm or bottom hadron with $\pT>1\GeV$ lies within $\dR<0.4$ of its
axis and at least two of its charged decay products are among the jet's charged particles; the tag inputs are the tag
itself, the invariant mass and the number of these charged decay products, their fraction of the jet $\pT$, and the distance of their
direction from the jet axis. 
These are the main inputs of secondary-vertex taggers~\cite{CMS:2017wtu, ATLAS:2019bwq}.%

We address quark vs. gluon jet discrimination, light ($u, d, s$-jets) vs. heavy ($c, b$-jets)
 and $c$-jets vs. $b$-jets.
Jets are matched to the \pythia{} hard $2\to2$ scatterings: a jet is labeled by the flavor of the nearer of the
two outgoing partons of the hard process, if it lies within $\dR<0.4$ of the jet axis. Light-quark and gluon jets are
taken from the inclusive QCD samples. These also contain charm and bottom jets, but in small numbers; we therefore take
the charm and bottom jets from dedicated samples of $c\bar c$ and $b\bar b$ production instead. The quark class of the
quark-gluon comparison contains light, charm and bottom jets.
For this type of discrimination we consider RHIC jets with transverse momenta of $10$-$50\GeV$ and LHC jets
with $20$-$100\GeV$, in three bins each, with $|\eta|<0.7$ at RHIC and $|\eta|<1.5$ at the LHC.
As shown in the upper two rows of Fig.~\ref{fig:auc}, the AUC grows with the transverse momentum of the jet:
for quark vs. gluon jets from about $0.70$ to $0.82$ at RHIC and from $0.76$ to $0.83$ at the LHC, and for charm vs.
bottom jets from $0.67$ to $0.82$ at RHIC. Without vertex information light and heavy jets remain hard to separate,
with AUCs of $0.68$-$0.71$ at both energies. Below we discuss the lowest bins in more detail; above $20\GeV$ the three
sets of observables give similar AUCs.
As Table~\ref{tab:classify} shows, for these jets the gradient-boosted trees and the Fisher discriminant give AUC values within $0.015$
of each other, except for charm vs. bottom jets with the vertex-tag inputs, where the trees are higher by $0.03$-$0.05$.
The jet-morphology and conventional inputs give similar AUCs for LHC jets and for light vs.\ heavy jets at RHIC.
For the softest quark vs.\ gluon jets at RHIC with $p_T=10$-$20\GeV$, the \pythia{} AUC is $0.731$ for jet morphology and $0.703$ for the conventional inputs. The shifts of $0.014$ and $0.022$ in Table~\ref{tab:classify} arise from the same change of generator and cannot be treated as independent errors.
In the case of the charm vs. bottom discrimination the jet morphology input works clearly better than the conventional input in the $10$-$20\GeV$ bin (0.727 vs. 0.674) and yields similar results for the $20$-$35\GeV$ bin.
The combination of both inputs adds at most $0.013$ to the better of the two sets for quark vs. gluon, light vs. heavy and charm vs. bottom jet classifications, which means that both sets of inputs capture largely the same information on jet substructure.
For the softest RHIC jets, where the jet morphology performs better, adding the conventional observables to it
raises the AUC by at most $0.013$, while adding the jet morphology to the conventional observables raises it by up to
$0.066$ (charm vs. bottom, $10$-$20\GeV$). In this bin the jet morphology thus contains most of the information of the
conventional observables, but not vice versa.
We regard the close agreement between the AUC values obtained with conventional and jet-morphology inputs as a validation of our wavelet-based framework.
The gain of the jet morphology for the softest RHIC jets shows in addition that it captures information that the
standard observables, computed from the \akt{} constituents, miss: when the wavelet image holds only the \akt{}
constituents, the jet-morphology AUC for quark vs. gluon jets at $10$-$20\GeV$ drops from $\SysAucRHICNom$ to
$\SysAucRHICAkt$ on the same events. At these momenta part of the quark-gluon difference lies in wide-angle structures
that the wavelet tree attaches to the jet.

A significant improvement in the AUC value is obtained if we combine both inputs with the vertex-tag input.
In this case the AUC for charm vs. bottom jet discrimination increases from 0.740 to 0.850 in the \mbox{$10$-$20\GeV$} bin and from 0.822 to 0.906 in the \mbox{$20$-$35\GeV$} bin.
In the case of the light vs. heavy jet discrimination, the increase in AUC value is even larger, namely from 0.681 to 0.908 in the $10$-$20\GeV$ bin and from 0.707 to 0.932 in the $20$-$35\GeV$ bin.
This trend persists in the case of the LHC jets, where conventional and jet morphology inputs give similar AUC values and where the combination of both inputs with the vertex tagging significantly improves the light vs. heavy jet and charm vs. bottom jet discrimination.
Most of this gain comes from the tag itself: the tag inputs alone give an AUC of $\AucRHIClhtagB$ for light against
heavy jets at RHIC, $10$-$20\GeV$, and with the jet-morphology observables they reach $\AucRHIClhwavtagB$, see
Fig.~\ref{fig:vertex}. For charm against bottom jets at $10$-$20\GeV$ the jet morphology adds more to the tag than
the conventional observables do ($\AucRHICcbwavtagB$ against $0.809$): the tag sees only the decay products,
while the morphology also sees how the decay of the heavy hadron spreads its momentum over the jet.
Figure~\ref{fig:vertex} shows that the tag provides the main contribution to the AUC for heavy-flavor tagging at all transverse momenta: alone it gives AUCs
of $0.78$-$0.87$, and adding either set of jet-substructure observables raises them by a further $0.03$-$0.07$. Above
$20\GeV$ the conventional observables and the jet morphology add about the same to the tag.%

For boosted-object tagging, we use LHC jets with $\Rseed=0.8$ and transverse momenta of $300$-$1000\GeV$. We compare top vs.\ QCD, W vs.\ QCD, and top vs.\ W jets. In the top and W samples, the seed axis must lie within $\dR<0.6$ of the corresponding hadronically decaying top quark or W boson in the \pythia{} hard process. The QCD background includes all selected jets from the inclusive QCD sample, without parton matching. Over the full momentum range, jet morphology gives a higher AUC than the conventional observables in all three comparisons. The AUCs are $0.943$ vs.\ $0.919$ for top vs.\ QCD, $0.901$ vs.\ $0.884$ for W vs.\ QCD, and $0.913$ vs.\ $0.870$ for top vs.\ W. Combining both sets adds little to the morphology AUC. The bottom row of Fig.~\ref{fig:auc} shows that the gain persists in every momentum bin. For the two comparisons involving top jets, it is largest at $300$-$450\GeV$, where only $16\%$ of selected top jets have all three decay partons within $\dR<0.8$ of the seed axis. In this bin, morphology raises the AUC by $0.028$ for top vs.\ QCD and by $0.055$ for top vs.\ W. At $650$-$1000\GeV$, the corresponding gains are $0.011$ and $0.007$. For W vs.\ QCD, the gain ranges from $0.013$ to $0.018$ across the three bins. To compare wavelet and Cambridge/Aachen branch observables at the same angular coverage, we build both trees from particles within $\dR<2\Rseed$ of the seed axis. Both taggers use six observables measured on that full disc: constituent multiplicity, $p_T^D$, the angularities $\lambda_{1/2}$, $\lambda_1$ and $\lambda_2$, and ungroomed mass. We test them on $300$-$450\GeV$ jets, restricting the top sample to jets with at least one decay parton outside the seed radius. Adding wavelet morphology to the six common observables gives a top vs.\ QCD AUC of $0.941$ ($60$ inputs in total). Adding Cambridge/Aachen branch observables gives $0.936$ ($16$ inputs in total).

\begin{figure}[tbp]
\centering
\includegraphics[width=\textwidth]{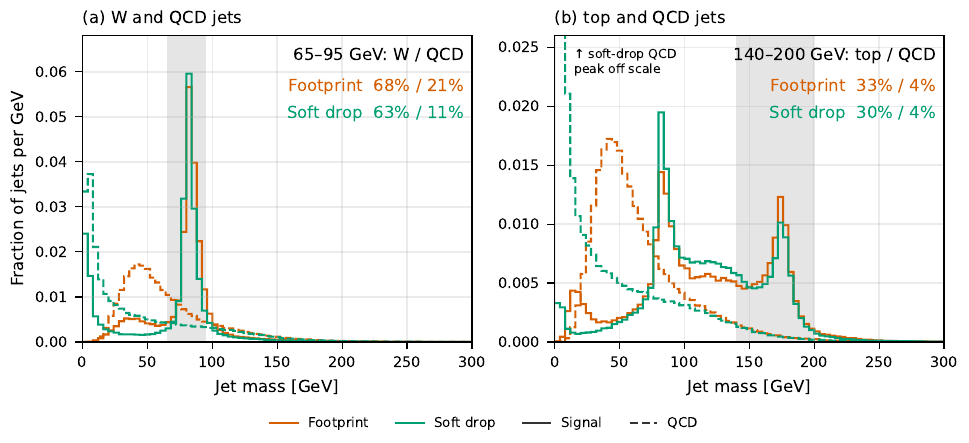}
\caption{Footprint and soft-drop mass distributions for hadronic W jets (a) and top jets (b), each compared with inclusive QCD jets at $300$-$1000\GeV$. Solid and dashed lines denote signal and background. Each distribution is normalized to all jets of its class. Shading marks the mass windows and the percentages give their signal and background acceptances.}
\label{fig:masses}
\end{figure}

As an additional validation of our wavelet-based approach, in Fig.~\ref{fig:masses}  we compare the jet mass reconstructed from the
footprint with the \softdrop mass, since the mass is the most direct signature of a boosted decay.
In the $65$-$95\GeV$ mass window for $300$-$1000\GeV$ jets, the footprint accepts $\MwinWmwavI\%$ of W jets and
$\MwinQCDWmwavI\%$ of QCD jets, compared with $\MwinWmsdI\%$ and $\MwinQCDWmsdI\%$ for the \softdrop mass.
For top jets the two
masses place similar fractions in the $140$-$200\GeV$ window ($\MwintopmwavI\%$ using the footprint mass and $\MwintopmsdI\%$ using the \softdrop mass), limited by the
many top quarks at the lowest momenta whose decay products are not all contained in the jet.

Hadronic top-quark decays are also a source of boosted W bosons in data, used for example to measure the efficiency of
W tagging~\cite{CMS:2014rsx}. Among $450$-$650\GeV$ top jets with three hard branches matched one-to-one to the three decay
partons, the order of the tree splits identifies the two W daughters in $\WtIdHierB\%$ of cases,
while choosing the branch pair closest in mass to $m_W$ succeeds in $\WtIdMassB\%$. Even when all three decay prongs are resolved, the pair mass is a more reliable guide than the tree ordering to which two prongs came from the W boson.

\FloatBarrier %
\section{Summary and Outlook}
\label{sec:conclusions}

In this study, we developed a generic jet substructure framework based on wavelet analysis and computer vision algorithms.
Our approach uses the axes of conventional \akt{} jets as seeds and applies \textit{Starlet} wavelets~\cite{Starck:2007uwt,Starck:2006book,
Starck:2010sparse} to perform a multiscale (multi-level) analysis of regions of the event plane centered on \akt{} axes, resolving the jet substructure objects (which we refer to as ``blobs'') at each detail level.
The boundary of each blob is identified using the computer vision algorithm by Chazal \textit{et al.}~\cite{Chazal:2013tomato, Edelsbrunner:2002persistence}.
We demonstrated that our representation of jet substructure contains sufficient information to be used in a variety of jet substructure studies.
In particular, we showed that our algorithm can be used to determine the jet radius  dynamically. 
The jet radius determined in this way thus becomes a jet substructure observable ($R_d$)  in its own right, which can be used to discriminate between quark and gluon jets in a manner similar to jet angularities.
In this regard, $R_d$ can be viewed as a way to adjust the  \textit{ad hoc} radius parameter  in the \akt{} jet reconstruction algorithm on a per-jet basis. 

Our aim in this study was not to develop yet another algorithm for  dynamic determination of jet radius, but rather to establish a general framework for jet substructure studies.
To support this point we demonstrated that our approach can be effectively applied to various tagging problems.
In particular, we showed that a set of jet-morphology observables derived from the substructure blobs can be used to discriminate between quark- and gluon-initiated jets, yielding AUC values comparable to those obtained with conventional jet substructure observables for the LHC jets, and higher ones for the softest RHIC jets. 
The same conclusion holds for the discrimination of light- from heavy-flavor jets and of charm from bottom jets, again with a higher AUC for the softest RHIC jets in the charm vs.\ bottom case. For boosted W bosons and top quarks the jet-morphology exceeds the conventional set, for top quarks most strongly at the lowest momenta. 
We found that the jet-morphology performs better where the jet is soft or wide compared with the \akt{} jet radius: for soft RHIC jets our algorithm collects structures beyond the \akt{} constituents that carry part of the quark-gluon difference.

Building on earlier wavelet tagging and multi-resolution jet finding~\cite{Rentala:2014bxa, Volobouev:2009rv, Monk:2014uza}, we link blobs at adjacent \textit{Starlet} scales by their shared transverse momentum to define the jet footprint and its branches. The fact that our approach leads to AUC values close to those obtained with conventional jet substructure observables should be regarded as a cross-check of our representation of jet substructure and not as its deficiency.
As we have demonstrated, a further improvement in tagging accuracy can be achieved, for example, by combining our approach with conventional input and vertex information, and most of this gain is reached with the jet-morphology observables and the vertex information alone.
A detailed comparison between the most efficient taggers and our approach, as well as a more efficient version of our tagging algorithm, will be published elsewhere.

There are several directions in which the results of this study can be developed.
First, our wavelet-based jet reconstruction algorithm needs \akt{} jet axes as seeds. 
Whereas dependence on the \akt{} seeds does not cause any obstacles to our jet substructure studies, it would be interesting to investigate whether our algorithm can be made completely \mbox{\akt{}-independent}.
Another interesting direction of research is to further improve the accuracy of the jet taggers developed in this paper. 
We defined a set of jet-morphology observables, which we used to train a standard gradient-boosted tree classifier.  
Boosted decision trees may not always be the best classifier. 
Therefore, in  future work we plan to consider modern machine-learning architectures to reach even higher tagging accuracy.
Finally, we plan to apply our generic representation of jet substructure to various aspects of jet physics, in particular to extend our framework to more complex collision systems such as proton-nucleus and nucleus-nucleus collisions. 

\acknowledgments
The work of EF, RE and AD is supported by US Department of Energy Contract No.~DE-FG02-96ER40988. The work of OF is supported  by the Research Council of Finland Project No. 361179, and through the Centre of Excellence in Quark Matter.
Parts of the Python code used for the wavelet-based analysis of jet substructure presented in this work were developed and benchmarked with the assistance of \mbox{Claude Opus 5.5} (Anthropic) and \mbox{GPT-6.2 Astra} (OpenAI). 
All code was reviewed, tested and validated by the authors, who take full
responsibility for its correctness and for the results reported here.
The trumpet audio sample we used to illustrate how the continuous wavelet transform works   was recorded by M.~Sorohan~\cite{Sorohan:trumpet} and is distributed with the librosa~\cite{librosa:data} package.

The analysis code and event samples are available from the authors upon request.

\appendix
\section{\texorpdfstring{An algorithm to identify blob boundaries}{An algorithm to identify blob boundaries}}
\label{app:blobs}

In Section~\ref{sec:star_jets} we used \textit{Starlet} wavelets to convert the ($\eta$, $\phi$) plane into level images containing ``blob''-like shapes resolving jet substructure objects such as two- and three-prong structures.
To identify the boundary of each such blob we used the computer vision algorithm by Chazal \textit{et al.}~\cite{Chazal:2013tomato, Edelsbrunner:2002persistence}. 
Here we briefly describe how this algorithm works.

\begin{figure}[htb]
\centering
\includegraphics[width=0.8\textwidth]{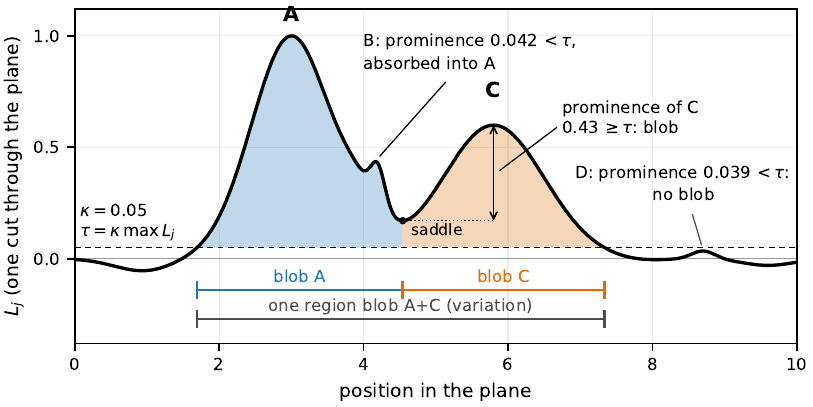}
\caption{The blob definition on a one-dimensional cut through a level image $L_j$. Dashed line: the threshold
$\tau_j=\kappa\max L_j$ with $\kappa=0.05$; the cut is normalized to $\max L_j=1$, so that $\tau_j=0.05$. Prominence
blobs: A, which absorbs the shallow fluctuation B (prominence below $\tau_j$), and C, separated from A by a
deep saddle; the weak peak D is not a blob. The vertical arrow at the peak of C marks its prominence above the saddle. Shading shows the pixels assigned to A and C. A simple threshold cut would join them.}
\label{fig:prominence}
\end{figure}

To this end, in Fig.~\ref{fig:prominence} we sketch a one-dimensional cut through a level image. 
The main concept is explained in terms of ``peaks''  and ``saddles''. 
The peaks are defined simply as pixels corresponding to local maxima of the level image and the saddle of a peak is the point where the region growing around that peak first touches a region that belongs to a higher peak.
The pixels are swept from the highest value down, and connected regions grow around their peaks; when two regions meet at a saddle, the one with the lower peak survives as a separate blob only if its prominence, the height of its peak above the saddle, is at least $\tau_j=\kappa\max L_j$, with $\kappa=0.05$ as in Section~\ref{sec:star_jets}. 
The shallow fluctuation B is therefore absorbed
into the structure A, the structure C behind a deep saddle is a blob of its own, and the weak peak D, below $\tau_j$, is not a blob. Each surviving peak keeps the connected pixels assigned to it with $L_j\geq\tau_j$.

We checked how the reconstruction choices affect the morphology AUC for quark vs.\ gluon jets in
lowest bins at both colliders and for top vs.\ QCD jets at $450$-$650\GeV$ at the LHC. Changing only
$\kappa$ from $0.05$ to $0.025$ or $0.10$ gives maximum absolute AUC changes of $0.0057$ at RHIC,
$0.0030$ for LHC quark vs.\ gluon jets and $0.0047$ for boosted jets. When we also vary the blob definition,
pixel size and grid alignment, disc radius, and particle and seed momentum thresholds one at a time,
the largest absolute changes are approximately $0.010$, $0.015$ and $0.005$, respectively.

\section{\texorpdfstring{Classification tables}{Classification tables}}
\label{app:tables}
Table~\ref{tab:benchmark} the vertex-tag results and Table~\ref{tab:classify} gives the flavor and boosted-jet AUCs.
We use held-out events, equal class weights and background weights matched to the signal in $\pT$ and $|\eta|$.
The conventional set has seven inputs for $\Rseed=0.4$ and five for $\Rseed=0.8$.
Statistical errors use 100 test-event bootstrap replicas. For inputs without vertex tags we add the spread across
three training splits in quadrature. The generator error is the absolute change in AUC when the \pythia-trained classifier
is tested on \herwig{}~7.3.0 with the same processes, decays, jet definitions, labels and event counts.

\begin{table}[htbp]
\centering
\caption{Boosted-tree AUCs for the vertex tag alone and with conventional or jet-morphology
observables. Each entry gives the statistical uncertainty followed by the generator uncertainty.
}%
\label{tab:benchmark}
\small
\begin{tabular}{@{}lccc@{}}
\toprule
comparison & tag alone & conventional + tag & jet morphology + tag \\
\midrule
\multicolumn{4}{@{}l}{RHIC, $\Rseed=0.4$, 10-20 GeV} \\
light / heavy & 0.845 $\pm$ 0.001 $\pm$ 0.018 & 0.897 $\pm$ 0.001 $\pm$ 0.002 & 0.903 $\pm$ 0.001 $\pm$ 0.003 \\
charm / bottom & 0.779 $\pm$ 0.002 $\pm$ 0.021 & 0.809 $\pm$ 0.002 $\pm$ 0.031 & 0.843 $\pm$ 0.001 $\pm$ 0.014 \\
\midrule
\multicolumn{4}{@{}l}{RHIC, $\Rseed=0.4$, 20-35 GeV} \\
light / heavy & 0.870 $\pm$ 0.001 $\pm$ 0.026 & 0.931 $\pm$ 0.001 $\pm$ 0.006 & 0.926 $\pm$ 0.001 $\pm$ 0.007 \\
charm / bottom & 0.855 $\pm$ 0.002 $\pm$ 0.041 & 0.897 $\pm$ 0.002 $\pm$ 0.039 & 0.900 $\pm$ 0.002 $\pm$ 0.031 \\
\midrule
\multicolumn{4}{@{}l}{LHC, $\Rseed=0.4$, 20-35 GeV} \\
light / heavy & 0.846 $\pm$ 0.002 $\pm$ 0.023 & 0.906 $\pm$ 0.002 $\pm$ 0.015 & 0.902 $\pm$ 0.002 $\pm$ 0.015 \\
charm / bottom & 0.821 $\pm$ 0.003 $\pm$ 0.037 & 0.852 $\pm$ 0.002 $\pm$ 0.027 & 0.850 $\pm$ 0.002 $\pm$ 0.023 \\
\bottomrule
\end{tabular}
\end{table}

\begin{table}[htbp]
\centering
\caption{
Test AUCs for boosted trees (statistical and generator uncertainties) and the linear Fisher discriminant (generator uncertainty). BDT: gradient-boosted decision trees.%
}%
\label{tab:classify}
\small
\renewcommand{\arraystretch}{0.90}
\begin{tabular}{@{}llcc@{}}
\toprule
comparison & observables & BDT AUC & Fisher AUC \\
\midrule
\multicolumn{4}{@{}l}{RHIC, $\Rseed=0.4$, 10-20 GeV} \\
quark / gluon & conventional & 0.703 $\pm$ 0.004 $\pm$ 0.022 & 0.702 $\pm$ 0.026 \\
 & jet morphology & 0.731 $\pm$ 0.003 $\pm$ 0.014 & 0.731 $\pm$ 0.016 \\
 & combined & 0.732 $\pm$ 0.004 $\pm$ 0.013 & 0.732 $\pm$ 0.016 \\
light / heavy & conventional & 0.676 $\pm$ 0.002 $\pm$ 0.017 & 0.676 $\pm$ 0.021 \\
 & jet morphology & 0.676 $\pm$ 0.003 $\pm$ 0.022 & 0.675 $\pm$ 0.026 \\
 & combined & 0.681 $\pm$ 0.003 $\pm$ 0.023 & 0.681 $\pm$ 0.027 \\
 & combined + tag & 0.908 $\pm$ 0.001 $\pm$ 0.003 & 0.908 $\pm$ 0.005 \\
charm / bottom & conventional & 0.674 $\pm$ 0.002 $\pm$ 0.045 & 0.673 $\pm$ 0.044 \\
 & jet morphology & 0.727 $\pm$ 0.002 $\pm$ 0.014 & 0.712 $\pm$ 0.010 \\
 & combined & 0.740 $\pm$ 0.002 $\pm$ 0.018 & 0.737 $\pm$ 0.016 \\
 & combined + tag & 0.850 $\pm$ 0.001 $\pm$ 0.014 & 0.811 $\pm$ 0.005 \\
\midrule
\multicolumn{4}{@{}l}{RHIC, $\Rseed=0.4$, 20-35 GeV} \\
quark / gluon & conventional & 0.784 $\pm$ 0.005 $\pm$ 0.011 & 0.786 $\pm$ 0.010 \\
 & jet morphology & 0.794 $\pm$ 0.004 $\pm$ 0.014 & 0.796 $\pm$ 0.014 \\
 & combined & 0.798 $\pm$ 0.005 $\pm$ 0.013 & 0.799 $\pm$ 0.014 \\
light / heavy & conventional & 0.704 $\pm$ 0.003 $\pm$ 0.008 & 0.706 $\pm$ 0.014 \\
 & jet morphology & 0.700 $\pm$ 0.003 $\pm$ 0.006 & 0.703 $\pm$ 0.012 \\
 & combined & 0.707 $\pm$ 0.003 $\pm$ 0.009 & 0.711 $\pm$ 0.014 \\
 & combined + tag & 0.932 $\pm$ 0.001 $\pm$ 0.006 & 0.934 $\pm$ 0.005 \\
charm / bottom & conventional & 0.809 $\pm$ 0.003 $\pm$ 0.023 & 0.808 $\pm$ 0.021 \\
 & jet morphology & 0.811 $\pm$ 0.003 $\pm$ 0.012 & 0.801 $\pm$ 0.009 \\
 & combined & 0.822 $\pm$ 0.003 $\pm$ 0.020 & 0.820 $\pm$ 0.018 \\
 & combined + tag & 0.906 $\pm$ 0.002 $\pm$ 0.034 & 0.873 $\pm$ 0.012 \\
\midrule
\multicolumn{4}{@{}l}{LHC, $\Rseed=0.4$, 20-35 GeV} \\
quark / gluon & conventional & 0.759 $\pm$ 0.006 $\pm$ 0.035 & 0.762 $\pm$ 0.036 \\
 & jet morphology & 0.758 $\pm$ 0.007 $\pm$ 0.032 & 0.760 $\pm$ 0.031 \\
 & combined & 0.764 $\pm$ 0.006 $\pm$ 0.035 & 0.764 $\pm$ 0.031 \\
light / heavy & conventional & 0.685 $\pm$ 0.007 $\pm$ 0.017 & 0.693 $\pm$ 0.013 \\
 & jet morphology & 0.679 $\pm$ 0.008 $\pm$ 0.011 & 0.688 $\pm$ 0.009 \\
 & combined & 0.686 $\pm$ 0.007 $\pm$ 0.011 & 0.695 $\pm$ 0.007 \\
 & combined + tag & 0.910 $\pm$ 0.002 $\pm$ 0.013 & 0.912 $\pm$ 0.013 \\
charm / bottom & conventional & 0.720 $\pm$ 0.005 $\pm$ 0.003 & 0.720 $\pm$ 0.002 \\
 & jet morphology & 0.720 $\pm$ 0.004 $\pm$ 0.002 & 0.705 $\pm$ 0.004 \\
 & combined & 0.732 $\pm$ 0.004 $\pm$ 0.005 & 0.727 $\pm$ 0.003 \\
 & combined + tag & 0.861 $\pm$ 0.002 $\pm$ 0.028 & 0.814 $\pm$ 0.002 \\
\midrule
\multicolumn{4}{@{}l}{LHC, $\Rseed=0.8$, 300-1000 GeV} \\
top / QCD & conventional & 0.919 $\pm$ 0.001 $\pm$ 0.007 & 0.888 $\pm$ 0.008 \\
 & jet morphology & 0.943 $\pm$ 0.001 $\pm$ 0.006 & 0.922 $\pm$ 0.007 \\
 & combined & 0.946 $\pm$ 0.001 $\pm$ 0.006 & 0.927 $\pm$ 0.007 \\
W / QCD & conventional & 0.884 $\pm$ 0.001 $\pm$ 0.020 & 0.832 $\pm$ 0.031 \\
 & jet morphology & 0.901 $\pm$ 0.001 $\pm$ 0.020 & 0.852 $\pm$ 0.024 \\
 & combined & 0.905 $\pm$ 0.001 $\pm$ 0.020 & 0.865 $\pm$ 0.026 \\
top / W & conventional & 0.870 $\pm$ 0.001 $\pm$ 0.014 & 0.836 $\pm$ 0.020 \\
 & jet morphology & 0.913 $\pm$ 0.001 $\pm$ 0.004 & 0.879 $\pm$ 0.005 \\
 & combined & 0.915 $\pm$ 0.001 $\pm$ 0.006 & 0.886 $\pm$ 0.007 \\
\bottomrule
\end{tabular}
\end{table}

\FloatBarrier%
\bibliographystyle{JHEP}
\bibliography{references_updated}
\end{document}